\documentclass[aps,prmaterials,reprint,floatfix,superscriptaddress,amsmath,amssymb,longbibliography]{revtex4-2}
\usepackage[T1]{fontenc}
\usepackage{amsmath,amssymb,graphicx,booktabs}
\begin{document}
\title{Machine Learning--Accelerated Search for Half-Heusler Compounds with Low Lattice Thermal Conductivity}
\author{Rustam Arabov}
\affiliation{Skolkovo Institute of Science and Technology, Bolshoy Boulevard, 30, p.1, Moscow, Russia, 121205}
\author{Konstantin Sozykin}
\affiliation{Skolkovo Institute of Science and Technology, Bolshoy Boulevard, 30, p.1, Moscow, Russia, 121205}
\author{Alexander Shapeev}
\affiliation{Skolkovo Institute of Science and Technology, Bolshoy Boulevard, 30, p.1, Moscow, Russia, 121205}
\affiliation{Digital Materials LLC, Kutuzovskaya str., 4A, Odintsovo, 143001, Russia}
\author{Nikita Rybin}
\affiliation{Skolkovo Institute of Science and Technology, Bolshoy Boulevard, 30, p.1, Moscow, Russia, 121205}
\affiliation{Digital Materials LLC, Kutuzovskaya str., 4A, Odintsovo, 143001, Russia}
\affiliation{Moscow Engineering Physics Institute, Kashirskoe Highway 31, Moscow, 115409, Russia}
\affiliation{Moscow Institute of Physics and Technology, Institutsky lane 9, Dolgoprudny, Moscow region, 141700, Russia}

\begin{abstract}
Half-Heusler compounds are promising candidates for thermoelectric applications, where low lattice thermal conductivity (LTC) is one of the key performance criteria. In this work, we perform a multistage search for half-Heusler compounds with intrinsically low LTC. First, we apply the SISSO algorithm to derive an analytical expression for rapid LTC estimation. Second, we generate a set of 23,769 half-Heusler compounds and prescreen them for potentially low LTC using the SISSO-derived expression. Third, we compute LTCs for the selected materials with higher accuracy using an approach based on the solution of the Boltzmann transport equation for phonons with the MatterSim machine-learned interatomic potential. Finally, by means of the approach based on temperature dependent effective potentials, we obtain precise LTC values for the four materials with the lowest estimated LTCs. The following half-Heusler compounds are identified as promising for thermoelectric applications after the multistage search: LaPdSb (LTC = 2.3 W/m/K at 300 K), NaCuTe (LTC = 0.9 W/m/K at 300 K), LaPdAs (LTC = 0.2 W/m/K at 300 K), and LaPdP (LTC = 0.6 W/m/K at 300 K).

\end{abstract}
\maketitle

\section{\label{sec:intro}Introduction}

Semiconducting half-Heusler compounds are attractive for thermoelectric energy conversion because of their favorable electronic transport properties~\cite{zeier2016half}. Reducing the lattice thermal conductivity (LTC), denoted by $k_l$, can improve the thermoelectric figure of merit, $ZT$, provided the electronic power factor is preserved~\cite{snyder2008complex}. The chemical diversity of half-Heusler compounds offers scope to identify stoichiometric compounds with intrinsically low LTC~\cite{carrete2014high}.

Previous studies have combined first-principles calculations with machine learning to screen half-Heusler semiconductors for low LTC~\cite{carrete2014high}. Tran{\aa}s et al.~\cite{tranaas2022lattice} calculated reference conductivities for 122 half-Heuslers, and Bhattacharjee et al.~\cite{indian_hh_sisso} investigated which descriptors best predict LTC across this family. Extending explicit phonon transport calculations to thousands of candidate structures remains computationally demanding because evaluating phonon scattering requires calculation of anharmonic force constants~\cite{broido2007first}.

Here, we screened 23,769 symmetry-inequivalent half-Heusler site arrangements. For the 933 dynamically stable structures with a non-zero calculated band gap, we estimated LTC using an expression derived by means of the Sure Independence Screening and Sparsifying Operator  (SISSO) approach~\cite{ouyang2018sisso}. Subsequent LTC calculations with the approach based on the solution of Boltzmann transport equation (BTE)~\cite{Togo2015_phono3py_theory} for phonons with MatterSim interatomic potential~\cite{mattersim} identified 284 compounds with predicted LTC at or below 5~$\mathrm{W\,m^{-1}\,K^{-1}}$ at 300~K. For four selected compounds (LaPdAs, LaPdP, LaPdSb, NaCuTe), we calculated temperature-dependent force constants using the temperature dependent effective potentials method (TDEP)~\cite{hellman2013temperature} with moment tensor potentials (MTP)~\cite{shapeev2016moment} as interatomic interaction models. For these four compounds, the LTC values were obtained based on these temperature-dependent force constants. The resulting LTC values range from 0.2~$\mathrm{W\,m^{-1}\,K^{-1}}$ for LaPdAs to 2.3~$\mathrm{W\,m^{-1}\,K^{-1}}$ for LaPdSb.

\section{\label{sec:com-met}Computational methodology}

\subsection{Structure of half-Heusler compounds}

\begin{figure}[tbp]
\centering
\includegraphics[width=\linewidth]{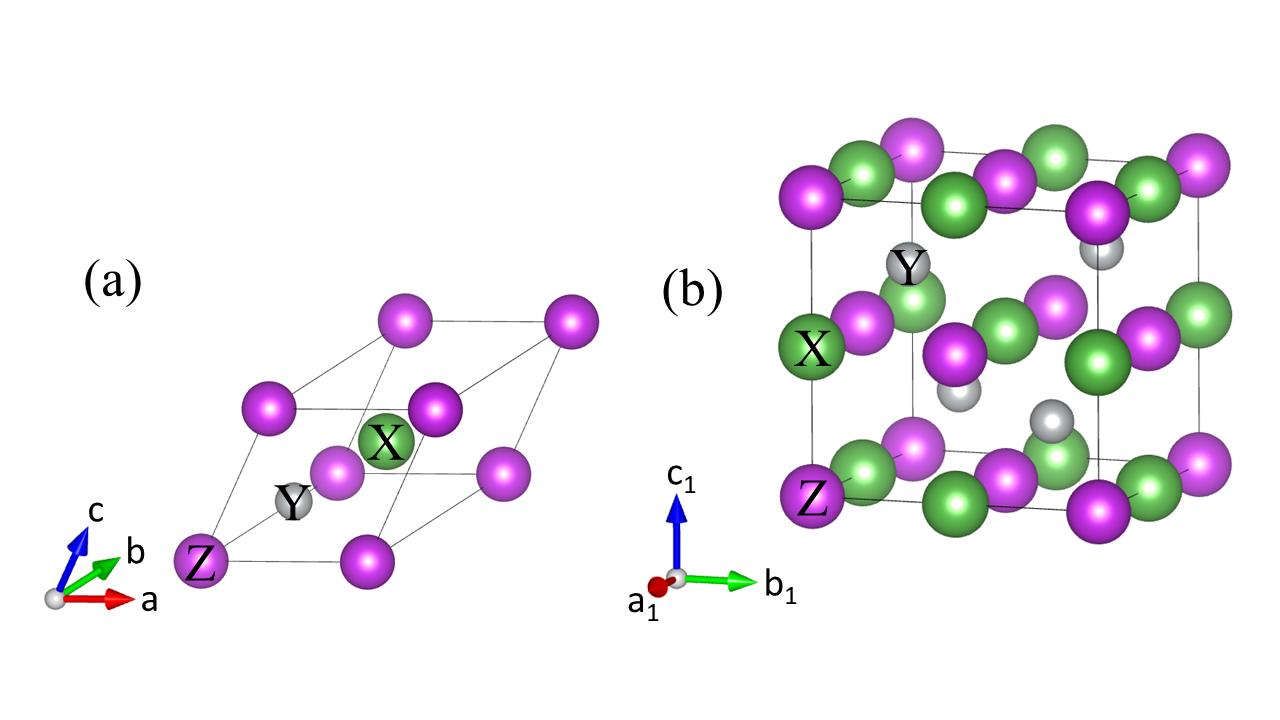}\par\medskip
\caption{\label{fig:hh_cell}\label{fig:ptable} Primitive (a) and conventional (b) cells of a half-Heusler compound XYZ.}
\end{figure}

Half-Heusler compounds have the general chemical formula XYZ and crystallize in space group $\rm F\bar{4}3m$. In this structure, X occupies the 4b Wyckoff position within a primitive cell at fractional coordinates (1/2, 1/2, 1/2), Y resides at the 4c site (1/4, 1/4, 1/4), and Z occupies the 4a position at the origin (0, 0, 0), as shown in Fig.~\ref{fig:hh_cell}. The X and Z sublattices collectively form a NaCl-type rocksalt subunit, whereas the Y atoms occupy half of the eight tetrahedral interstitial sites within this rocksalt framework~\cite{hh_struc_description,graf2011half}. The Z atoms are usually chosen from elements in groups 14 through 16, while X and Y are selected from groups 1 through 12, subject to the condition that the atomic radius of X is larger than that of Y.

\subsection{LTC prediction with SISSO}

To enable rapid initial screening of half-Heusler compounds for low LTC, we employed the Sure Independence Screening and Sparsifying Operator (SISSO) algorithm~\cite{ouyang2018sisso, ghiringhelli2015sisso}. SISSO is a compressed-sensing-based symbolic regression method that identifies physically interpretable descriptors from an immense space of candidate features by combining elementary operations. This approach has been successfully applied to accelerate materials discovery by establishing composition--structure--property relationships without the need for computationally expensive first-principles simulations \cite{ouyang2018sisso, ghiringhelli2015sisso}.

The training dataset for our SISSO model was constructed using previously reported properties of 122 half-Heusler compounds from the work of Tran\aa s et al. \cite{tranaas2022lattice}. In that study, all lattice thermal conductivity values were obtained at 300 K using the TDEP-based approach with DFT calculations. The dataset of half-Heusler compounds was randomly partitioned into training and test sets, yielding 95 compounds for training and 27 compounds for independent testing, ensuring that the test set spanned approximately the full range of LTC values present in the dataset. 

The feature space for the SISSO model comprised a comprehensive set of elemental and structural descriptors. For each element in a half-Heusler compound XYZ, we included atomic mass, atomic radius, and Pauling electronegativity. These elemental features were complemented by macroscopic material properties such as conventional cubic lattice parameter, mean-square group velocity of acoustic phonon modes and the average atomic mass of the elements in the compound. All elemental properties were obtained from the Mendeleev library \cite{mendeleev_lib}, while phonon-related properties were computed using phonopy software~\cite{Togo2023_phono3py_implement} with pre-trained MatterSim 1M interatomic potential.

The SISSO model was constructed using the SISSO++ software package \cite{sissopp}. The operator set employed for descriptor construction included unary and binary operations: inverse, addition, absolute difference, subtraction, multiplication, division, powers from two to four, and natural logarithm. The descriptor space was explored with the maximum model dimension set to 8, the maximum rung set to 7, and the maximum number of primary features in a final feature set to 5. This selection of hyperparameters balanced model interpretability with predictive accuracy while maintaining computational efficiency during the descriptor search process.

We applied the expression derived using SISSO to filter candidate half-Heusler compounds with potentially low thermal conductivity before proceeding to more computationally demanding LTC calculations. The lists of compounds included in the training and test sets for obtaining the model with SISSO and a description of MatterSim  architecture are given in the Supplementary Material.

\subsection{\label{sec:bte}Calculation of LTC with the approach based on the solution of the Boltzmann transport equation}

After filtering candidate materials with potentially low LTC, we used a method based on the solution of the Boltzmann transport equation in the relaxation-time approximation, as implemented in the Phono3py package~\cite{ltc_bte, Togo2023_phono3py_implement, Togo2015_phono3py_theory}, to obtain more accurate LTC values. The procedure for LTC calculation in this BTE-based approach was as follows. First, the unit cell of the compound of interest was relaxed using the FIRE method and the Fr\'echet cell filter in ASE \cite{ase} until the forces dropped below $5\cdot10^{-3}$ eV/\AA. Second, the second- and third-order force constants were calculated using the supercell method~\cite{supercell_method} with atomic displacements of 0.02 \AA, as implemented in Phono3py \cite{Togo2023_phono3py_implement}. The $4\times4\times4$ and $3\times3\times3$ supercells were used for computing the second- and third-order force constants, respectively. The second-order force constants were then used to obtain the phonon dispersion relations. From these phonon dispersions, the group velocities $\textbf{v}_{q\nu}$ and heat capacities $C_{q\nu}$ were computed using the following equations:

\begin{equation}
    \textbf{v}_{q\nu} = \frac{\partial\omega_{q\nu}}{\partial q}
    \label{eq:gv}
\end{equation}

\begin{equation}
   C_{q\nu} = k_\mathrm{B}
\left(\frac{\hbar\omega_{q\nu}}{k_\mathrm{B} T} \right)^2
\frac{\exp(\hbar\omega_{q\nu}/k_\mathrm{B}
T)}{[\exp(\hbar\omega_{q\nu}/k_\mathrm{B} T)-1]^2}
\label{eq:heat_cap}
\end{equation}

where $v_{q\nu}$, $C_{q\nu}$, and $\omega_{q\nu}$ are the group velocity, heat capacity, and frequency of the phonon mode $\nu$ at the point $q$ in the Brillouin zone, respectively.

Finally, LTC was calculated according to the following expression \cite{Togo2015_phono3py_theory}:

\begin{equation}
    k_l = \frac{1}{NV_c}\sum_{q\nu}\tau_{q\nu} C_{q\nu}\textbf{v}_{q\nu}\otimes\textbf{v}_{q\nu}
    \label{eq:kappa}
\end{equation}
where $C_{q\nu}$, $v_{q\nu}$, and $\tau_{q\nu}$ are the heat capacity, group velocity, and lifetime of the phonon mode $\nu$ at the point $q$ in the Brillouin zone, respectively (all phonon modes are included in the summation). A $12\times12\times12$ $q$-point mesh was used in the calculations of $C_{q\nu}$, $v_{q\nu}$, and $\tau_{q\nu}$.
$V_c$ is the unit cell volume, and $N$ is the number of unit cells in the supercell.

The phonon lifetimes $\tau_{q\nu}$ were computed from the imaginary part of the phonon self-energies. For this, the third-order force constants were calculated. Mathematical details of the phonon lifetime calculation can be found in Refs.~\cite{Togo2015_phono3py_theory, Togo2023_phono3py_implement}.

\subsection{Calculation of LTC with the TDEP-based approach}

For each of the four compounds selected for more accurate LTC calculations, MTPs were trained, and LTC values were calculated using the TDEP-based method. A description of MTP architecture and the MTP training procedure is given in the Supplementary Material. The effective second- and third-order interatomic force constants (IFCs) were fitted to the atomic configurations and corresponding interatomic forces sampled from molecular dynamics (MD) trajectories generated in the canonical (NVT) ensemble at 300~K. Each MD simulation was performed for 125 ps, comprising an initial equilibration period of 25 ps followed by a production run of 100 ps. A total of 1,000 configurations sampled at intervals of 100 fs during the production run were used to extract the effective IFCs. The MD simulations were performed using 96-atom supercells constructed from the primitive unit cells according to the following transformation matrix:

$\begin{pmatrix}
-2 & \phantom{-}2 &\phantom{-}2 \\
\phantom{-}2 & -2& \phantom{-}2 \\
\phantom{-}2 & \phantom{-}2& -2 \\
\end{pmatrix}$.

The LTC values were subsequently obtained by the BTE-based method, as implemented in the TDEP software package~\cite{knoop2024tdep}, using the extracted temperature-dependent effective IFCs and a $12\times12\times12$ $q$-point mesh. A detailed theoretical formulation of the TDEP method can be found in the works of Hellman et al.~\cite{hellman2013temperature} and Knoop et al.~\cite{knoop2024tdep}.

\section{\label{sec:res-dis}Results and discussion}

\subsection{Prediction of LTC with SISSO}

The following model derived with SISSO was used to predict the lattice thermal conductivity (LTC) of half-Heusler compounds at 300~K. During the derivation of this expression, the model was constrained to be invariant under the interchange of the $X$ and $Z$ elements. The coefficients were fitted to the natural logarithm of the 300~K LTC for 97 compounds. The resulting expression is as follows:

\begin{equation}\label{eq:sisso}
\begin{split}
\ln\!\left[
  \frac{k_l(300~{\rm K})}{\mathrm{W \cdot m^{-1}\cdot K^{-1}}}
\right]
={}& c_0 + a_0 \ln P
 + a_1 \ln\!\left(\frac{MV^3}{A^3}\right) \\
 &+ a_2 \ln\!\left(1+D^2P^4\right) \\
 &+ a_3 \left|\ln\!\left(\frac{m_Y}{M_{XZ}}\right)\right| \\
 &+ a_4 \ln\!\left(1+\Delta_m^2P^3\right) \\
 &+ a_5 \ln\!\left(1+\Delta_\chi^2P^3\right) \\
&+ a_6 \ln \bar b
 + a_7 \ln\!\left(1+\Delta_b^2\right).
\end{split}
\end{equation}

The values of the coefficients in the expression (\ref{eq:sisso}) are given in the Supplementary Material. The descriptors are defined as follows:

\begin{equation}
\begin{aligned}
A &= \frac{a}{6~\text{\AA}}, &
V &= \frac{v_{\rm ac,RMS}}{4~{\rm km\cdot s^{-1}}}, \\
M &= \frac{m_X+m_Y+m_Z}{300~{\rm u}}, &
P &= A\frac{r_X+r_Z}{300~{\rm pm}}, \\
D &= \frac{|r_X-r_Z|}{100~{\rm pm}}, &
M_{XZ} &= \frac{m_X+m_Z}{2}, \\
\Delta_m &= \frac{|m_X-m_Z|}{100~{\rm u}}, &
\Delta_\chi &= |\chi_X-\chi_Z|, \\
b_I &= \frac{\sqrt{3}\,a}{4(r_Y+r_{I})}, &
\bar b &= \frac{b_X+b_Z}{2}, \\
\Delta_b &= b_X-b_Z.
\end{aligned}
\end{equation}

Here, $a$ is the relaxed conventional cubic lattice parameter, and $m_I$, $r_I$, and $\chi_I$ are the atomic mass, atomic radius, and Pauling electronegativity of element $I$, respectively. In the definition of $b_I$, $a$ and the radii are expressed in the same length units (\AA{}). The quantity $v_{\rm ac,RMS}$ is the root-mean-square acoustic group speed,

\begin{equation}
v_{\rm ac,RMS}
= \left(\frac{1}{N}\sum_{j=1}^{N}v_j^2\right)^{1/2},
\end{equation}

where $v_j$ is the magnitude of the phonon group velocity of acoustic mode $j$, and $N$ is the number of retained modes. The phonon frequencies were calculated using MatterSim~1M and a $4\times4\times4$ supercell at each point of the full $\Gamma$-centered $12\times12\times12$ mesh.

\begin{figure}[tbp]
\centering
\includegraphics[width=\linewidth]{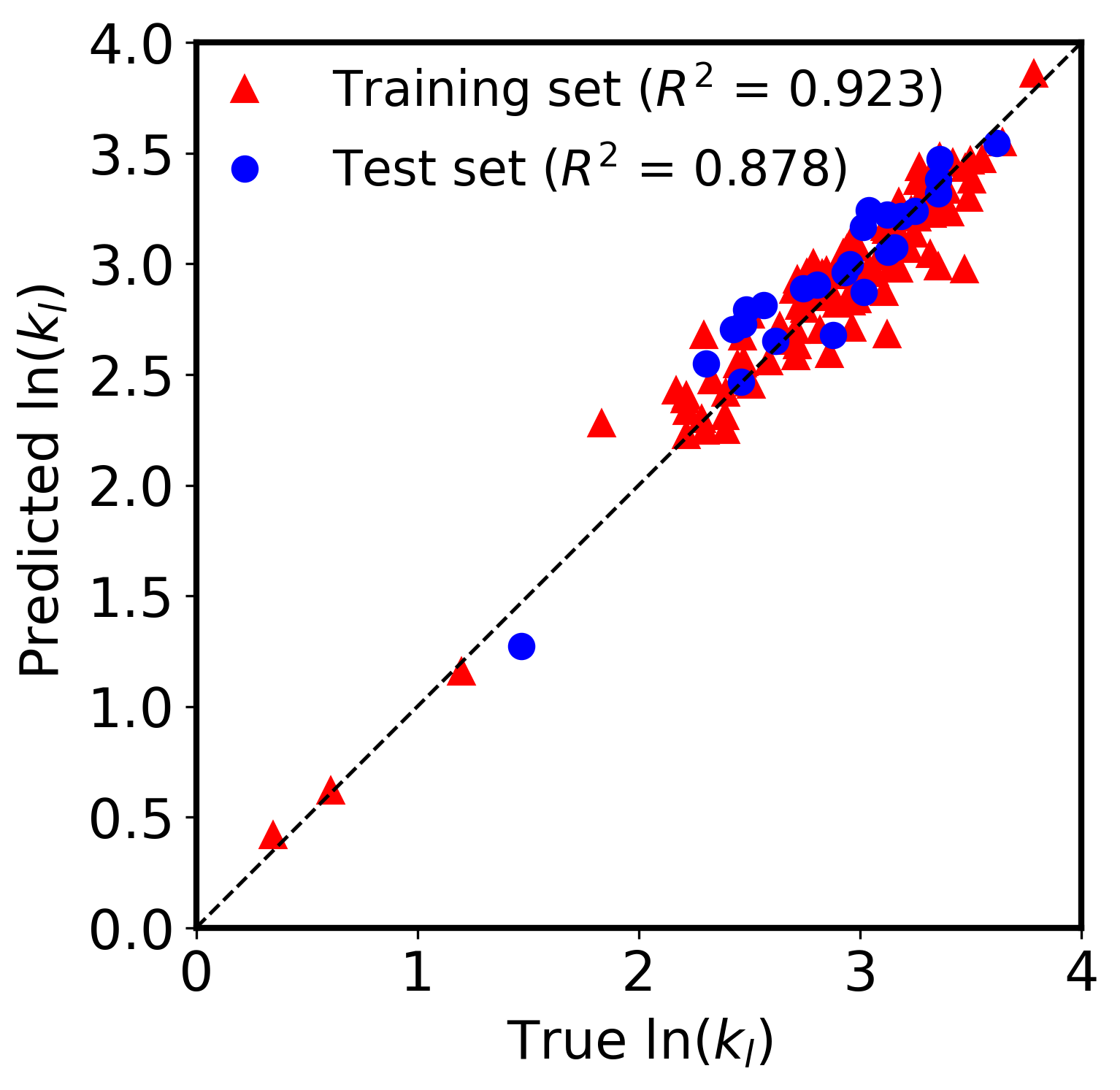}
\caption{\label{fig:ltc_comp_main} Comparison of $\ln(k_l)$ values obtained using the SISSO-derived expression (predicted $\ln(k_l)$) and the corresponding LTC values from the work of Tran\aa s et al.~\cite{tranaas2022lattice} (true $\ln(k_l)$). LTC is expressed in $\mathrm{W\,m^{-1}\,K^{-1}}$ before the logarithm is taken.}
\end{figure}

The first term involving $P$ accounts for the lattice parameter and the atomic sizes of the $X$ and $Z$ elements. The second term combines the acoustic group velocity with $M/A^3$, which is proportional to the mass density. Its positive coefficient is consistent with higher LTC at higher acoustic group velocity. The remaining terms account for the $X$--$Z$ size mismatch, mass contrasts between sites, the $X$--$Z$ electronegativity difference, and the contrast between the normalized $Y$--$X$ and $Y$--$Z$ bond lengths. Among the descriptors entering the model, only $\Delta_b$ changes sign when $X$ and $Z$ are interchanged, and $\Delta_b$ appears squared. The predicted LTC is therefore unchanged by this interchange. The model gave $R^2=0.923$ on the training set and $R^2=0.878$ on the 25-compound test set for $\ln k_l$. The results of LTC predictions for compounds from the training and test sets are given in Fig.~\ref{fig:ltc_comp_main}.

\subsection{Search for half-Heusler compounds with low LTC}

\begin{figure}[tbp]
\centering
\includegraphics[width=\linewidth]{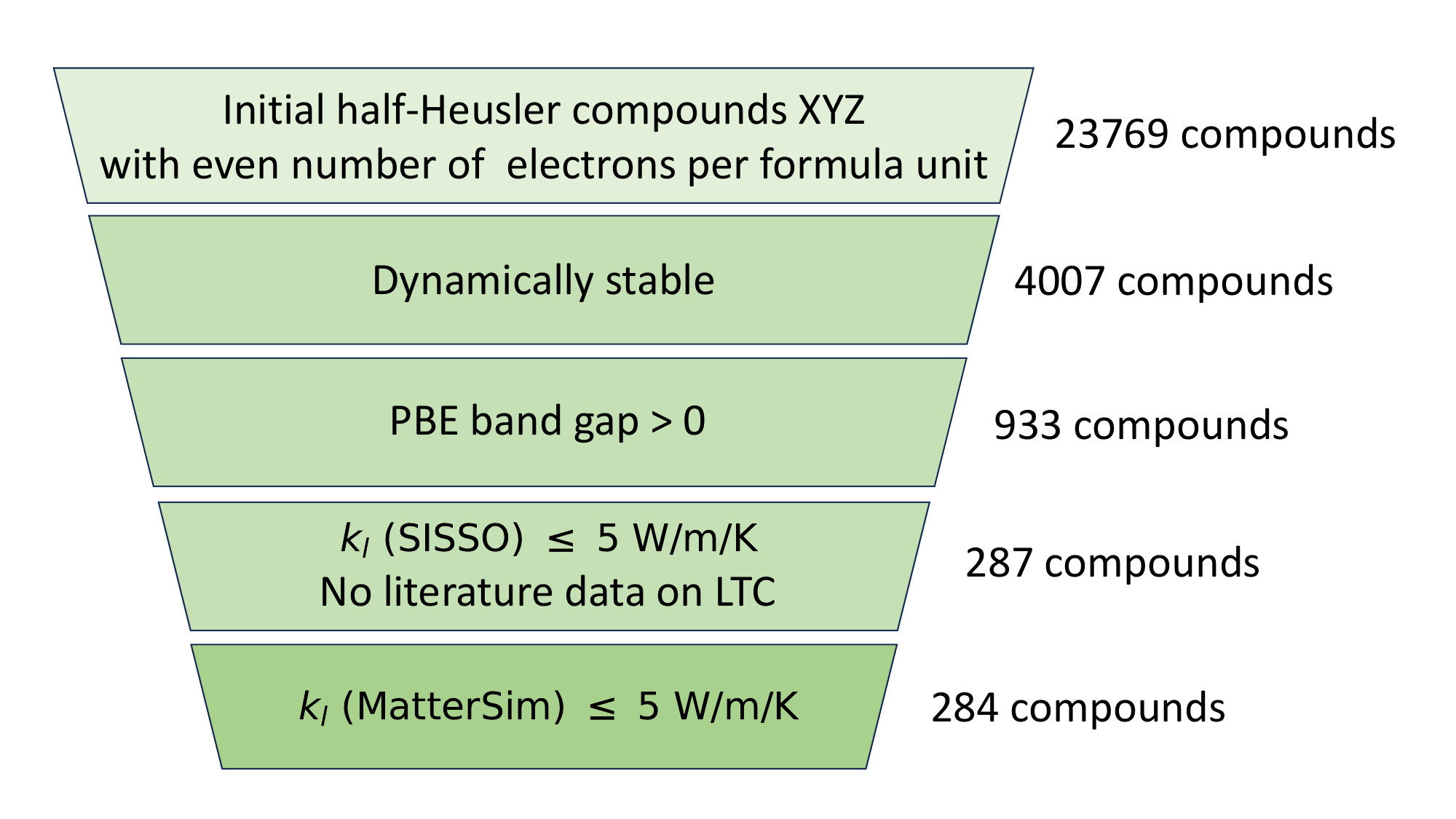}
\caption{\label{fig:search_scheme} Schematic representation of the procedure for searching for half-Heusler compounds with low LTC. $k_l$ (SISSO) denotes the calculation of LTC at 300 K using expression (\ref{eq:sisso}) and sound velocities obtained using pre-trained MatterSim 1M. Here, $k_l$ (MatterSim) denotes the calculation of LTC at 300 K using the BTE-based approach with MatterSim 1M as an interatomic potential.}
\end{figure}

The procedure for searching for half-Heusler compounds with low LTC is shown schematically in Fig.~\ref{fig:search_scheme}. Initially, 23,769 symmetry-inequivalent cells with a half-Heusler structure were generated from all possible combinations of three of the elements listed in the Supplementary Material that yield an even number of valence electrons per formula unit.

Each unit cell was relaxed using pre-trained MatterSim 1M. Among the symmetry-inequivalent compounds with the same chemical composition (e.g., NaCuTe, NaTeCu, and CuNaTe), the dynamically stable one with the lowest potential energy per unit cell was chosen for further calculations. The dynamical stability of these compounds was assessed by checking for the absence of imaginary phonon frequencies computed using pre-trained MatterSim 1M. For the 4,007 dynamically stable materials, electronic band gap values were obtained with DFT. After that, for the 933 compounds with non-zero band gaps, the LTC at 300 K was estimated using expression (\ref{eq:sisso}). The details of the band gap calculations and the distribution of LTC values for the dynamically stable semiconducting half-Heusler compounds are given in the Supplementary Material.

For compounds with predicted LTC values below 5 W/m/K and no available literature data on LTC, further calculations were performed using the BTE-based approach in combination with MatterSim 1M. These calculations identified 284 low-LTC compounds ($k_l^{\rm BTE}\leq5$~W/m/K as computed with MatterSim 1M). Among these materials, four compounds were selected for accurate LTC computation. For these candidates, LTCs were computed using the TDEP-based method and MTPs for modelling interatomic interactions. The resulting LTC values for these compounds are given in Table~\ref{tab:low_ltc_compounds}.

\begin{table*}[t]
\caption{\label{tab:low_ltc_compounds}%
LTC values at 300 K obtained with different methods for the four semiconducting half-Heusler compounds with LTC below 5 W/m/K (computed using the BTE+MatterSim approach). The compounds marked with an asterisk have already been described as promising thermoelectric materials in the literature~\cite{nacute_ltc_dft, lapdsb}.
}
\centering
\small
\setlength{\tabcolsep}{4pt}
\begin{tabular}{@{}cccc@{}}
\toprule
 & \multicolumn{3}{c}{Method for obtaining LTC} \\
\cmidrule(l){2-4}
Compound & Expression (\ref{eq:sisso}) & \shortstack{BTE-based approach\\with MatterSim} & \shortstack{TDEP-based approach\\with MTP} \\
\midrule
LaPdSb* & 1.9  W/m/K& 2.0  W/m/K &  2.3  W/m/K \\
NaCuTe* & 3.8 W/m/K & 0.4 W/m/K &  0.9 W/m/K \\
LaPdP &  2.5 W/m/K & 2.9 W/m/K & 0.6 W/m/K \\
LaPdAs & 1.6 W/m/K & 0.9 W/m/K & 0.2 W/m/K \\

\bottomrule
\end{tabular}

\end{table*}

\section{\label{sec:conclusions}Conclusions}

In the present work, we applied a multistage machine learning framework for the efficient discovery of half-Heusler compounds with low LTC, which are of particular interest for thermoelectric applications. The framework operates as a hierarchical screening pipeline. First, for each dynamically stable half-Heusler compound with a non-zero band gap, an initial LTC estimate is obtained using a SISSO-derived analytical expression, with structural properties computed via pre-trained MatterSim 1M. Second, compounds with a non-zero band gap and predicted LTC below 5 W/m/K are promoted to a more accurate BTE-based calculation using MatterSim 1M. Third, compounds with LTC (computed with BTE+MatterSim) below 5 W/m/K undergo a final high-accuracy calculation using the TDEP-based approach with compound-specific MTPs trained on DFT data. Applying this hierarchical framework, we successfully identified four materials with intrinsically low LTC and obtained accurate LTC values for them. These LTC values are 2.3 W/m/K, 0.9 W/m/K, 0.6 W/m/K, and 0.2 W/m/K at 300 K for LaPdSb, NaCuTe, LaPdP, and LaPdAs, respectively. Beyond these discoveries, our methodology establishes a general, scalable, and interpretable route for the rapid screening of materials with ultra-high or ultra-low LTC, addressing a critical need in computational materials design.

The Supplementary Material contains additional information about the procedure for LTC prediction with SISSO, the interatomic potentials architecture and training, and the DFT calculations performed to obtain the band gap values for the half-Heusler compounds.

\section*{Acknowledgements}
N.R. acknowledges funding from the Russian Science Foundation (RSF) grant number 26-73-00291 with regards to the lattice dynamics calculations. A.S. acknowledges funding from the RSF grant number 23-13-00332-P with regards to SISSO model development.

\bibliography{references}

@article{mattersim,
  title={{MatterSim}: A deep learning atomistic model across elements, temperatures and pressures},
  author={Yang, Han and Hu, Chenxi and Zhou, Yichi and Liu, Xixian and Shi, Yu and Li, Jielan and Li, Guanzhi and Chen, Zekun and Chen, Shuizhou and Zeni, Claudio and others},
  journal={arXiv preprint arXiv:2405.04967},
  year={2024}
}

@article{ltc_bte,
  title = {Lattice thermal conductivities of two {SiO}$_2$ polymorphs by first-principles calculations and the phonon Boltzmann transport equation},
  author = {Mizokami, Keiyu and Togo, Atsushi and Tanaka, Isao},
  journal = {Phys. Rev. B},
  volume = {97},
  issue = {22},
  pages = {224306},
  numpages = {10},
  year = {2018},
  month = {Jun},
  publisher = {American Physical Society}
}

@article{Togo2015_phono3py_theory,
  title = {Distributions of phonon lifetimes in Brillouin zones},
  author = {Togo, Atsushi and Chaput, Laurent and Tanaka, Isao},
  journal = {Phys. Rev. B},
  volume = {91},
  issue = {9},
  pages = {094306},
  numpages = {31},
  year = {2015},
  month = {Mar},
  publisher = {American Physical Society}
}

@article{Togo2023_phono3py_implement,
year = {2023},
month = {jun},
publisher = {IOP Publishing},
volume = {35},
number = {35},
pages = {353001},
author = {Atsushi Togo and Laurent Chaput and Terumasa Tadano and Isao Tanaka},
title = {Implementation strategies in phonopy and phono3py},
journal = {Journal of Physics: Condensed Matter},
}

@article{supercell_method,
  title = {First-Principles Determination of the Soft Mode in Cubic {${\mathrm{ZrO}}_{2}$}},
  author = {Parlinski, K. and Li, Z. Q. and Kawazoe, Y.},
  journal = {Physical Review Letters},
  volume = {78},
  issue = {21},
  pages = {4063--4066},
  numpages = {0},
  year = {1997},
  month = {May},
  publisher = {American Physical Society}
}

@article{ase,
  title={The atomic simulation environment---a Python library for working with atoms},
  author={Hjorth Larsen, Ask and J{\o}rgen Mortensen, Jens and Blomqvist, Jakob and Castelli, Ivano E and Christensen, Rune and Du{\l}ak, Marcin and Friis, Jesper and Groves, Michael N and Hammer, Bj{\o}rk and Hargus, Cory and others},
  journal={Journal of Physics: Condensed Matter},
  volume={29},
  number={27},
  pages={273002},
  year={2017},
  publisher={IOP Publishing}
}

@article{shapeev2016moment,
  title={Moment tensor potentials: A class of systematically improvable interatomic potentials},
  author={Shapeev, Alexander V},
  journal={Multiscale Modeling \& Simulation},
  volume={14},
  number={3},
  pages={1153--1173},
  year={2016},
  publisher={SIAM}
}

@article{graf2011half,
title={Simple rules for the understanding of {Heusler} compounds},
author={Graf, Tanja and Felser, Claudia and Parkin, Stuart SP},
journal={Progress in Solid State Chemistry},
volume={39},
number={1},
pages={1--50},
year={2011},
publisher={Elsevier},
doi={10.1016/j.progsolidstchem.2011.02.001}
}

@article{zeier2016half,
title={Engineering half-{Heusler} thermoelectric materials using {Zintl} chemistry},
author={Zeier, Wolfgang G and Schmitt, Jennifer and Hautier, Geoffroy and Aydemir, Umut and Gibbs, Zachary M and Felser, Claudia and Snyder, G Jeffrey},
journal={Nature Reviews Materials},
volume={1},

pages={16032},
year={2016},
publisher={Nature Publishing Group},
doi={10.1038/natrevmats.2016.32}
}

@article{broido2007first,
title={Intrinsic lattice thermal conductivity of semiconductors from first principles},
author={Broido, DA and Malorny, M and Birner, G and Mingo, N and Stewart, DA},
journal={Applied Physics Letters},
volume={91},
number={23},
year={2007},
publisher={AIP Publishing},
pages={231922},
doi={10.1063/1.2822891}
}

@article{ouyang2018sisso,
title={SISSO: A compressed-sensing method for identifying the best low-dimensional descriptor in an immensity of offered candidates},
author={Ouyang, Runhai and Curtarolo, Stefano and Ahmetcik, Emre and Scheffler, Matthias and Ghiringhelli, Luca M},
journal={Physical Review Materials},
volume={2},
number={8},
pages={083802},
year={2018},
publisher={APS}
}

@article{carrete2014high,
title={Finding unprecedentedly low-thermal-conductivity half-{Heusler} semiconductors via high-throughput materials modeling},
author={Carrete, Jes{\'u}s and Li, Wu and Mingo, Natalio and Wang, Shidong and Curtarolo, Stefano},
journal={Physical Review X},
volume={4},
number={1},
pages={011019},
year={2014},
publisher={American Physical Society},
doi={10.1103/PhysRevX.4.011019}
}

@article{indian_hh_sisso,
  title={Thorough descriptor search to machine learn the lattice thermal conductivity of half-Heusler compounds},
  author={Bhattacharjee, Dipanwita and Kundavu, Krishnaraj and Saraswat, Deepanshi and Raghuvanshi, Parul R and Bhattacharya, Amrita},
  journal={ACS Applied Energy Materials},
  volume={5},
  number={7},
  pages={8913--8922},
  year={2022},
  publisher={ACS Publications}
}

@misc{mendeleev_lib,
   author = {Mentel, {\L}ukasz},
   title = {{mendeleev} -- A Python resource for properties of chemical elements, ions and isotopes},
   url = {https://github.com/lmmentel/mendeleev},
   version = {1.2.0},
   year = {2014--},
}

@article{ghiringhelli2015sisso,
title={Learning physical descriptors for materials science by compressed sensing},
author={Ghiringhelli, Luca M and Vybiral, Jan and Levchenko, Sergey V and Draxl, Claudia and Scheffler, Matthias},
journal={Physical Review Letters},
volume={114},
number={10},
pages={105503},
year={2015},
publisher={American Physical Society}
}

@article{sissopp,
title={SISSO++: A software package for sure independence screening and sparsifying operator},
author={Neyts, Erik C and Ouyang, Runhai and Ahmetcik, Emre and Ghiringhelli, Luca M},
journal={Computer Physics Communications},
volume={293},
pages={108887},
year={2023},
publisher={Elsevier}
}

@article{hh_struc_description,
  title={Electronic structure as a guide in screening for potential thermoelectrics: Demonstration for half-Heusler compounds},
  author={Feng, Zhenzhen and Fu, Yuhao and Putatunda, Aditya and Zhang, Yongsheng and Singh, David J},
  journal={Physical Review B},
  volume={100},
  number={8},
  pages={085202},
  year={2019},
  publisher={APS}
}

@article{nacute_ltc_dft,
  title={First-principles assisted design of high-entropy thermoelectric materials based on half-Heusler alloys},
  author={Zhang, Chi and Yan, Na and Zhao, Changxin and Wei, Bingbo},
  journal={Journal of Applied Physics},
  volume={137},
  number={1},
  year={2025},
  publisher={AIP Publishing}
}

@article{lapdsb,
  title={LnPdSb (Ln= La, Gd): Promising intermetallics with large carrier mobility for high performance p-type thermoelectric materials},
  author={Sekimoto, Takeyuki and Kurosaki, Ken and Muta, Hiroaki and Yamanaka, Shinsuke},
  journal={Applied physics letters},
  volume={89},
  number={9},
  year={2006},
  publisher={AIP Publishing}
}

@article{tranaas2022lattice,
  title={Lattice thermal conductivity of half-Heuslers with density functional theory and machine learning: Enhancing predictivity by active sampling with principal component analysis},
  author={Tran{\aa}s, Rasmus and L{\o}vvik, Ole Martin and Tomic, Oliver and Berland, Kristian},
  journal={Computational Materials Science},
  volume={202},
  pages={110938},
  year={2022},
  publisher={Elsevier}
}

@article{hellman2013temperature,
  title={Temperature dependent effective potential method for accurate free energy calculations of solids},
  author={Hellman, Olle and Steneteg, Peter and Abrikosov, Igor A and Simak, Sergei I},
  journal={Physical Review B---Condensed Matter and Materials Physics},
  volume={87},
  number={10},
  pages={104111},
  year={2013},
  publisher={APS}
}

@article{knoop2024tdep,
  title={TDEP: Temperature dependent effective potentials},
  author={Knoop, Florian and Shulumba, Nina and Castellano, Alo{\"\i}s and Batista, JP Alvarinhas and Farris, Roberta and Verstraete, Matthieu J and Heine, Matthew and Broido, David and Kim, Dennis S and Klarbring, Johan and others},
  journal={The Journal of Open Source Software},
  volume={9},
  number={94},
  pages={6150},
  year={2024}
}

@article{snyder2008complex,
  author={Snyder, G. Jeffrey and Toberer, Eric S.},
  title={Complex thermoelectric materials},
  journal={Nature Materials},
  volume={7},
  pages={105--114},
  year={2008},
  doi={10.1038/nmat2090}
}
\end{document}